\documentclass{article} 
\usepackage{iclr2027_conference,times}
\usepackage{float}

\usepackage{amsmath,amsfonts,bm}

\def\eqref#1{equation~\ref{#1}}

\def\1{\bm{1}}

\DeclareMathAlphabet{\mathsfit}{\encodingdefault}{\sfdefault}{m}{sl}
\SetMathAlphabet{\mathsfit}{bold}{\encodingdefault}{\sfdefault}{bx}{n}

\usepackage{xcolor}
\usepackage{hyperref}
\definecolor{refpink}{HTML}{FF288C}
\usepackage{graphicx}
\usepackage{url}
\usepackage{array}
\usepackage{tabularx}
\usepackage{booktabs}
\usepackage{xcolor}
\usepackage{hyperref}
\hypersetup{
    colorlinks=true,
    citecolor=refpink
}
\usepackage{adjustbox}  
\usepackage{wrapfig}
\usepackage{needspace}
\usepackage{placeins}

\title{D2AVN: Efficient Direction-Decoupled Audio-Visual Navigation in Multi-Source and Reverberant Soundscapes}

\author{%
\parbox[t]{\dimexpr\textwidth-2\tabcolsep\relax}{%
    \centering
    \normalfont
    \textbf{Kaimin Mao \quad Haitian Zhang \quad Mohan Liu \quad Addison Lin Wang}\\[3pt]
    EmPACT Lab, School of EEE\\
    Nanyang Technological University, Singapore\\[3pt]
    \texttt{\{kaimin001,haitian003\}@e.ntu.edu.sg}\\
    \texttt{\{mohan.liu,linwang\}@ntu.edu.sg}
}%
}

\iclrfinalcopy
\begin{document}
\maketitle
\fancyhead{}
\lhead{Preprint}

\begin{figure}[!h]
    \centering
    \includegraphics[
        width=\linewidth,
        keepaspectratio
    ]{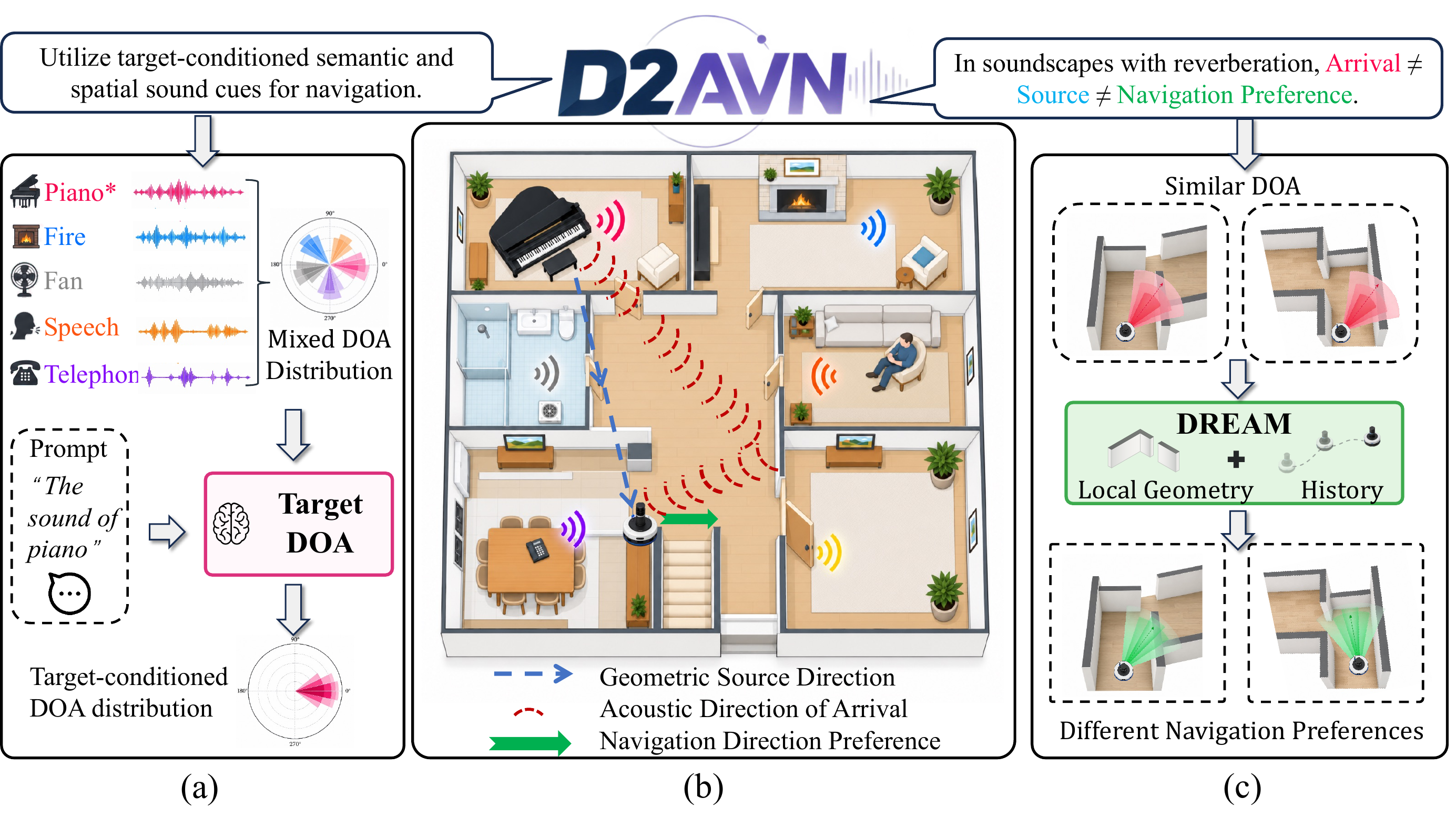}
    \vspace{-25pt}
    \caption{
    \textbf{Highlight of our proposed D2AVN framework.}
    D2AVN addresses audio-visual navigation in multi-source and reverberant environments
    by decoupling target-specific acoustic arrival direction from navigation-oriented directional preference.
    It isolates target arrival evidence from acoustic mixtures and directly adapts it into
    geometry-aware navigation preferences.
    \textbf{(a)} TargetDOA extracts target-specific acoustic arrival distributions from
    multi-source mixtures, conditioned on a target-text query.
    \textbf{(b)} geometric source direction (blue),
    acoustic Direction of Arrival (DOA) (pink), and
    navigation direction preference (green) can differ due to reverberation
    and local geometry.
    \textbf{(c)} DREAM adapts arrival evidence using local geometry and
    egomotion-aligned history, allowing similar acoustic arrival cues to yield
    different navigation preferences.
    }
    \label{fig:teaser}
\end{figure}

\begin{abstract}
Audio-Visual Navigation (AVN) empowers embodied agents to leverage the target-specific acoustic cues to complement visual perception, enabling them to locate sound sources that are visually occluded or outside their immediate field of view. Previous AVN methods predominantly derive directional guidance by estimating the \textit{geometric source direction}---the direct spatial vector from the agent to the target. However, this paradigm struggles in authentic indoor environments, where multi-source interference obscures target cues and reverberation causes the perceived acoustic \textit{Direction of Arrival (DOA)} to diverge significantly from the direct source path. To this end, we propose \textbf{D2AVN}, a novel \textit{direction-decoupled} framework that explicitly isolates target acoustic arrival evidence before translating it into actionable navigation guidance. Importantly, our D2AVN employs a novel target-conditioned DOA (\textbf{TargetDOA}) module that extracts target-specific arrival distributions directly from complex acoustic mixtures, utilizing paired target-only acoustic references that exclude competing sources while preserving environmental propagation. Then, our Depth-conditioned Reward-Aligned Egocentric Affordance Modeling (\textbf{DREAM}) module reshapes these arrival distributions into reward-aligned navigation direction preferences by incorporating local geometry and egomotion-aligned history. To facilitate robust policy learning in these complex spaces, we implement a training pipeline with effective online acoustic rendering and reinforcement learning. 
Extensive validation demonstrates that D2AVN achieves a \textbf{42.6\%} success rate with First-Order Ambisonics (FOA) and \textbf{26.4\%} with binaural audio. Notably, under matched binaural input, D2AVN outperforms the strongest evaluated baseline, MAGNet, by \textbf{54.4\%} in Success
weighted by Path Length (SPL) and \textbf{98.3\%} in Success weighted by Number of Actions (SNA), demonstrating substantial gains in navigation efficiency.
\end{abstract}

\vspace{-5pt}

\section{Introduction}
Navigation requires embodied agents to reach specified goals under partial observations in unseen 3D environments \citep{anderson2018evaluation, savva2019habitat, gao2026biologically, pan2026robot}.
Many methods rely primarily on egocentric visual observations, which are constrained by limited fields of view and scene occlusions \citep{mirowski2016learning, zhu2017target, gupta2017cognitive, wijmans2019dd}.
Acoustic observations carry both semantic and spatial information, providing complementary target cues when direct visual evidence is unavailable.
Audio-Visual Navigation (AVN) leverages acoustic cues to complement visual perception, enabling agents to navigate toward sound-emitting targets that are visually occluded or outside their current field of view \citep{chen2020soundspaces,chen2021semantic,chen2022soundspaces2}.

Existing AVN methods incorporate acoustic guidance through 1) implicit policy representations and 2) explicit localization. The former encodes spectrograms or acoustic maps into latent features, which are fused with visual features to learn a navigation policy through reinforcement learning, maximizing cumulative navigation rewards \citep{chen2020soundspaces,chen2021waypoints}.
However, these representations may entangle semantic and spatial information, increasing sensitivity to sound content and competing sources \citep{wang2023learning,shi2025enmus3}.
The latter instead estimates the \emph{geometric source direction}---the direction from the agent to the target---or its relative position, providing interpretable directional guidance. This interpretable spatial formulation offers a practical basis for navigation guidance and has been adopted in a range of AVN methods \citep{gan2020look,shi2025enmus3,zeng2026savnce}.

\noindent \textbf{Research Problem.} However, obtaining reliable guidance through explicit localization remains challenging in multi-source and reverberant indoor environments \citep{lee2026deepasa, opochinsky2025single}. 
Competing sounds obscure target-specific directional cues
\citep{jia2021multisource,li2017multiple}, while reverberation and occlusion can cause the acoustic \emph{Direction of Arrival (DOA)} \citep{gerstoft2016multisnapshot, zheng2024deep} to differ from geometric source direction (Fig.~\ref{fig:teaser}(b)).
DOA describes the direction from which target sound reaches the agent and therefore reflects environmental propagation \citep{an2018reflection,chen2022soundspaces2}.
Together, \textit{multi-source interference and propagation-dependent
arrivals make the geometric source direction difficult to infer
reliably from acoustic observations}.
Moreover, \textit{navigating towards the target requires more than obtaining a reliable target-conditioned DOA}.
The agent must also account for local geometry when choosing its movements: obstacles may require turns or detours rather than movement along the acoustic arrival direction \citep{gan2020look,chen2021waypoints}.
A navigation direction preference therefore reflects which directions are useful for navigating toward the target under these geometric constraints and need not coincide with the DOA.
These distinctions motivate an interesting idea of \textit{separating target-specific acoustic perception from navigation-oriented directional adaptation}.

\noindent \textbf{Our Contributions.} In light of this, we propose \textbf{D2AVN}, a novel \emph{direction-decoupled} framework that isolates target acoustic arrival evidence before translating it into actionable navigation guidance. Our D2AVN brings two key technical contributions. 
Firstly, we introduce Target-conditioned DOA (\textbf{TargetDOA}) that estimates target-specific arrival distributions from acoustic mixtures conditioned on a target query (Fig.~\ref{fig:teaser}(a), Sec.~\ref{sec:targetdoa}).
Instead of geometric source direction, its supervision uses paired target-only DOA that exclude competing sources while preserving environmental propagation. On top, we then propose Depth-conditioned Reward-Aligned Egocentric Affordance Modeling (\textbf{DREAM}). It transforms these distributions into reward-aligned navigation direction preferences using local depth geometry and egomotion-aligned history (Fig.~\ref{fig:teaser}(c), Sec.~\ref{sec:dream}).
Navigation rewards guide this transformation through the downstream actor-side objective, allowing DREAM to learn how to incorporate geometry and history into directional adaptation.
The resulting navigation preferences condition RGB-D fusion for recurrent action prediction, with the policy optimized using PPO while TargetDOA remains frozen.

To support training and evaluation in multi-source and   reverberant acoustic conditions, we construct a custom simulation setting by segmenting long-duration audio recordings into source clips and integrating them into SoundSpaces 2.0 \citep{chen2022soundspaces2} (Sec.~\ref{sec:acoustic_simulation}).
Online rendering of multiple concurrent sources incorporates environment-dependent sound propagation, producing soundscapes designed to better reflect real-world indoor acoustic conditions.
Our default configuration uses First-Order Ambisonics (FOA) \citep{au2021speech}, while a binaural variant enables input-modality-matched comparisons with binaural baselines.
Extensive evaluation in this setting demonstrates that D2AVN achieves success rates of \textbf{42.6\%} with FOA and \textbf{26.4\%} with binaural audio.
Notably, the binaural configuration achieves relative improvements of \textbf{166.9\%} in SPL and \textbf{227.4\%} in SNA over ENMuS$^3$, and \textbf{54.4\%} in SPL and \textbf{98.3\%} in SNA over MAGNet.
\section{Related Works}

\textbf{Audio-Visual Navigation.}
Audio-visual navigation combines auditory and visual observations to guide embodied agents toward sounding targets.
Early work integrates visual mapping \citep{konolige2008frameslam}, sound-source localization \citep{risoud2018sound}, and path planning \citep{gan2020look}, while SoundSpaces establishes end-to-end reinforcement learning from egocentric audio-visual observations in acoustically rendered 3D environments \citep{chen2020soundspaces, chen2021waypoints, younes2023catch}.
Semantic Audio-Visual Navigation further associates acoustic events with semantic objects and introduces short-duration sounds, motivating persistent multimodal memory for navigation after the target becomes silent \citep{chen2021semantic}.
More recent studies address interference and temporal continuity.
ENMuS$^3$ extracts target-specific semantic and spatial features from multi-source binaural observations and maintains multi-scale scene memory for navigation in noisy environments \citep{shi2025enmus3}. SAVN-CE introduces spatially and temporally continuous audio-visual observations, with MAGNet combining historical context and self-motion to maintain goal information during acoustic absence \citep{zeng2026savnce}. These approaches advance target inference and temporal reasoning, but leave the relationship between acoustic arrival evidence and navigation-effective directional guidance implicit.
\textit{Different from these works, our goal is to explicitly decouple target-specific acoustic perception from navigation-oriented directional adaptation.}

\textbf{Task-Oriented Spatial Representations for Navigation.}
Intermediate spatial representations connect multimodal perception with navigation decisions \citep{hong2023learning, zhang2025mapnav}.
AV-WaN combines spatially grounded acoustic memory with dynamically predicted waypoints learned end-to-end through reinforcement learning \citep{chen2021waypoints}. Goal-descriptor approaches instead maintain semantic and spatial
target information within persistent representations
\citep{chen2021semantic,zeng2026savnce}. Other methods regularize spatial features or adapt cross-modal fusion.
RAVN trains an acoustic geometry reasoner with geometric proxy supervision and uses its learned reliability cues to modulate visual features \citep{liu2026ravn}.
BDATP explicitly models binaural differences and introduces action-transition prediction as an auxiliary objective for generalizable navigation representations \citep{li2026bdatp}.
These formulations provide spatial memory, goal descriptors, reliability-aware features, or navigation subgoals, but do not explicitly formulate directional guidance as a transformation of
target-conditioned acoustic arrival evidence.
\textit{By contrast, our goal is to transform target-specific acoustic evidence into an explicit, reward-aligned directional prior. As part of the policy observation, this transformed directional bias helps the RL agent exploit DOA cues more effectively.}

\textbf{Target-Conditioned Acoustic Perception and Localization.}
Sound event localization and detection jointly identifies acoustic events and estimates their spatial directions \citep{adavanne2018sound, cao2019polyphonic}. SELDnet learns event activities and class-associated directions from multichannel recordings, while ACCDOA unifies activity and direction estimation through activity-coupled Cartesian vectors
\citep{adavanne2018sound,shimada2021accdoa}.
Beyond predefined event classes, text-queried sound event localization uses natural-language descriptions to specify the target source \citep{zhao2024text}. LuSeeL jointly performs language-conditioned binaural sound extraction and localization \citep{pan2026luseel}, while SelectTSL uses prompt-guided spatial features to estimate target directions and the number of active target sources \citep{jiang2026selecttsl}.
Although these methods improve target selectivity, their localization objectives recover annotated source directions.
In particular, the directional distributions in text-queried localization and LuSeeL are constructed around reference source azimuths, rather than derived from the target's reverberant arrival evidence \citep{zhao2024text,pan2026luseel}.
\textit{In contrast, our goal is to extract target-specific acoustic arrival evidence for navigation in multi-source and reverberant environments.
This disentangles target cues from competing sounds while preserving reflection-dependent directional information.}

\section{The Proposed D2AVN Framework}
\label{sec:method}

\subsection{Overview}
\label{sec:overview}

We consider target-conditioned audio-visual navigation in multi-source,
reverberant indoor environments.
Given a text query $c$, the agent navigates to the corresponding sound
source and declares arrival.
At step $t$, it receives RGB $I_t$, metric depth $D_t$, one-second FOA
audio $X_t\in\mathbb R^{4\times16000}$, pose $\xi_t$, and self-state
$u_t$, and selects among \textsc{MoveForward}, \textsc{TurnLeft},
\textsc{TurnRight}, and \textsc{Stop}.

\begin{figure}[t]
    \centering
    \includegraphics[width=0.95\linewidth]{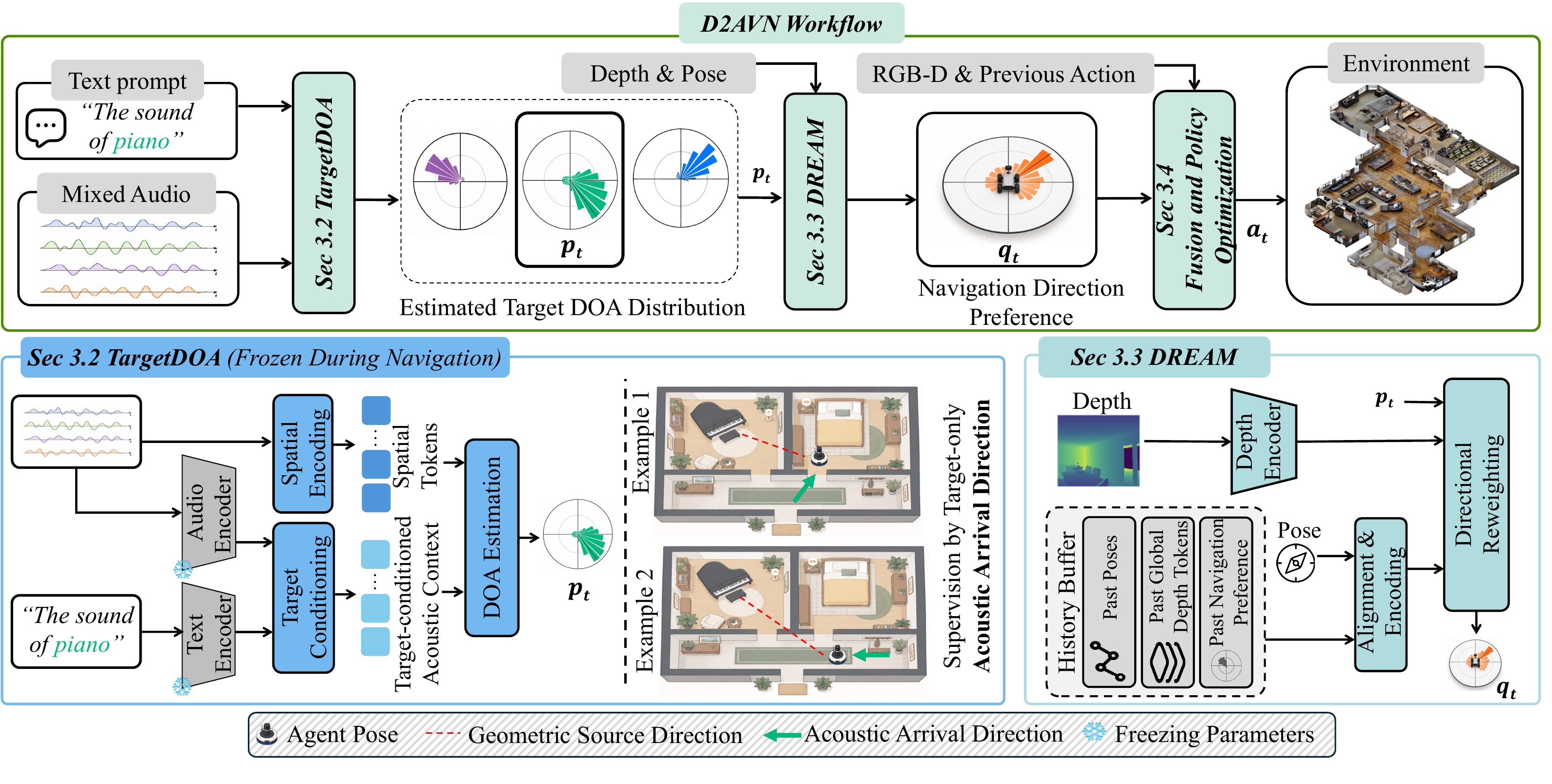}
    \caption{\textbf{Overview of D2AVN.}
    TargetDOA extracts target-specific arrival evidence $p_t$, with
    supervision derived from each mixture's target-only acoustic component (Sec. 3.2).
    DREAM adapts $p_t$ into a navigation preference $q_t$ using current
    depth geometry and pose-aligned history (Sec. 3.3).
    This preference conditions RGB-D fusion for recurrent action prediction (Sec. 3.4).
    TargetDOA remains frozen during navigation learning.}
    \label{fig:method}
    \vspace{-10pt}
\end{figure}

\textbf{D2AVN} separates target-specific acoustic perception from navigation adaptation and integrates directional guidance with vision.
As shown in Fig.~\ref{fig:method}, \textbf{TargetDOA} first estimates a target-specific acoustic arrival distribution $p_t$ from $X_t$ and $c$, following pretraining with paired target-only acoustic references rather than geometric source bearings.
\textbf{DREAM} then adapts $p_t$ into a navigation-preference distribution $q_t$ using local depth geometry and yaw-aligned, pose-conditioned history.
This adaptation is learned through the downstream actor-side objective with TargetDOA frozen.
Finally, $q_t$ conditions RGB-D fusion in a shared egocentric polar representation and is explicitly retained in the fused state for recurrent action prediction.
Both $p_t,q_t\in\Delta^{K-1}$ span $K=24$ uniformly spaced egocentric azimuth sectors, with forward at zero azimuth and positive angles to the right.

\vspace{-5pt}
\subsection{TargetDOA: Target-Conditioned Acoustic Arrival Estimation}
\label{sec:targetdoa}


\textbf{Insight:} Isolate target evidence from mixtures while preserving reverberation-dependent directional cues.
\textbf{TargetDOA} estimates the queried target's arrival distribution using target-conditioned semantics and spatial acoustic features.
Both variants use target-only acoustic references rather than geometric bearings.
The default model uses four-channel FOA input and $K=24$ egocentric azimuth bins.
For input-modality-matched comparisons with binaural baselines, we evaluate a two-channel, 12-bin variant motivated by front--back ambiguity.
Unless otherwise stated, the formulations below describe the FOA configuration.

\paragraph{Target-only acoustic supervision.}
We render multi-source audio mixtures with SoundSpaces 2.0 \citep{chen2022soundspaces2} and retain their per-source components.
Each mixture is paired with two distinct in-scene queries and their corresponding target-only references, encouraging query-dependent predictions from the same waveform.
Each reference shares the mixture's scene, receiver pose, and observation window, preserving target propagation while excluding competing sources.

For FOA, a window-averaged horizontal active-intensity proxy defines the egocentric reference under our world-frame convention:
\begin{equation}
\vartheta_t^{\mathrm{aco}}
=
\operatorname{wrap}\!\left[
\operatorname{atan2}\!\left(
\langle WZ\rangle_t,\langle WX\rangle_t
\right)-\psi_t
\right],
\label{eq:acoustic_reference}
\end{equation}
where $W,X,Z$ are channels of the target-only component for query $c$, $\langle UV\rangle_t$ is the sample average of $U_nV_n$ over the observation window, and $\psi_t$ is the receiver heading.
This reference summarizes the target's net acoustic direction, including propagation effects, without resolving individual paths.
For sector centers $\theta_k$, normalized soft labels are $y_t(k)\propto\exp[8\cos(\theta_k-\vartheta_t^{\mathrm{aco}})]$.
Query dependence is implicit in $p_t$, $y_t$, and $\vartheta_t^{\mathrm{aco}}$.

\paragraph{Target-conditioned DOA estimation.}
As shown in Fig.~\ref{fig:method}, the frozen \emph{Text Encoder} (T5-base) and \emph{Audio Encoder} (DAC-VAE) from SAM Audio \citep{shi2025samaudio} produce text tokens $T_c$ and audio tokens $A_t$, respectively.
\emph{Spatial Encoding} extracts modality-specific acoustic features.
For FOA, horizontal components are rotated into the receiver frame using $\psi_t$, then all four channels are scaled by a shared window-level RMS normalization gain.
The Audio Encoder receives the mixture's omnidirectional $W$ channel without this normalization.
Time--frequency intensity, coherence, diffuseness, and energy features are pooled across frequency using learned spatial reliability and relative signal energy, then temporally encoded into spatial tokens $S_t$.
In \emph{Target Conditioning}, text tokens query audio tokens through cross-attention to form a target-conditioned acoustic context.
In \emph{DOA Estimation}, spatial tokens query this context through a second cross-attention block, yielding target-conditioned spatial tokens $\widetilde S_t$.
Temporal pooling combines learned token scores, spatial reliability, and energy to obtain $h_t^{\mathrm{aco}}$.
A two-layer MLP $F_{\mathrm{doa}}$ with a GELU hidden activation predicts direction logits, followed by softmax:
\begin{equation}
p_t
=
\operatorname{softmax}\!\left(
F_{\mathrm{doa}}(h_t^{\mathrm{aco}})
\right).
\label{eq:targetdoa_prediction}
\end{equation}

\paragraph{Acoustic pretraining.}
For the FOA configuration, we minimize soft-label cross-entropy plus a directional cosine loss over mixture windows and paired queries:
\begin{equation}
\mathcal L_{\mathrm{aco}}
=
\mathbb E_{t,c}\!\left[
-\sum_{k=0}^{K-1}y_t(k)\log p_t(k)
+
1-\widehat\mu_t^\top e(\vartheta_t^{\mathrm{aco}})
\right],
\label{eq:targetdoa_loss}
\end{equation}
where $e(\theta)=[\sin\theta,\cos\theta]^\top$, $\mu_t=\sum_k p_t(k)e(\theta_k)$, and $\widehat\mu_t=\mu_t/\max(\|\mu_t\|_2,10^{-6})$.

Here, FOA pretraining applies one random virtual-heading rotation to each mixture group, consistently transforming its horizontal components and references across both queries and all group samples.
Meanwhile, evaluation retains deterministic preprocessing but disables random augmentation.
Target-only references are used solely for pretraining supervision.
Moreover, inference uses the mixed audio and query, with heading used for FOA coordinate conversion.
The acoustic front end is frozen during navigation learning.
The FOA implementation details and the binaural variant's input processing, reference construction, angular encoding, training objective, and interface to DREAM are provided in
Appendix.

\subsection{DREAM: Depth-conditioned Reward-aligned Egocentric Affordance Modeling}
\label{sec:dream}
\noindent \textbf{Insight:} Acoustic arrival evidence need not indicate an effective movement direction.
\textbf{DREAM} adapts $p_t$ using current depth geometry and pose-conditioned history, learning $q_t$ through the actor-side navigation objective rather than geometric-bearing or oracle direction supervision.
The output retains the angular representation of $p_t$ but is not another source-localization estimate.

\paragraph{Current geometry encoding.}
As shown in Fig.\ref{fig:method}, the \emph{Depth Encoder} extracts patch tokens $\mathbf D_t$ and a global token $d_t^{\mathrm g}$ from $D_t$.
Within \emph{Directional Reweighting}, a directional encoder maps $p_t$ and its distribution-derived features to $K$ tokens, preserving circular adjacency across the azimuth boundary.
These tokens query all current depth patches through cross-attention, yielding one geometry-conditioned context token per sector.
The global token is retained for history updates.

\paragraph{History alignment and encoding.}
The \emph{History Buffer} $\mathcal B_t$ stores up to 16 past states $(q_s,d_s^{\mathrm g},\xi_s,v_s)$, comprising navigation preferences, global depth contexts, receiver poses, and validity flags, with $s<t$.
Using the current pose, \emph{Alignment \& Encoding} applies a fractional circular shift $\mathcal R_{s\rightarrow t}$ based on relative yaw to align historical distributions with the current
angular frame.
Relative translation is a conditioning feature, not an exact geometric reprojection.
Aligned distributions, depth contexts, relative poses, and ages form history tokens $\widetilde{\mathcal B}_t$.
Within Directional Reweighting, the current geometry-conditioned tokens query this history through temporal cross-attention to produce sector contexts $\mathbf H_t$.
History also provides an explicit prior:
\begin{equation}
m_t=\mathcal N\!\left(
\sum_{s\in\mathcal B_t}
v_s e^{-\lambda_{\mathrm{age}}a_{s,t}}
\mathcal R_{s\rightarrow t}(q_s)
\right),
\label{eq:dream_history_prior}
\end{equation}
where $v_s$ indicates valid directional history, $a_{s,t}$ is its age, and $\lambda_{\mathrm{age}}$ controls decay.
$\mathcal N$ normalizes mass, returning a uniform distribution when no valid history exists.
History thus contributes both contextual features and a distribution-level reference.
The current tuple is appended only after prediction; the buffer resets at episode boundaries.

\paragraph{Directional reweighting.}
From pooled $\mathbf H_t$, distribution statistics, and history availability, DREAM predicts routing and correction gates $\alpha_t,g_t\in[0,1]$.
A sector-wise head produces $r_t\in\mathbb R^K$ with $\sum_k r_t(k)=0$ and $|r_t(k)|<2$.
Current and historical evidence are mixed before gated log-space correction:
\begin{subequations}
\label{eq:dream_reweighting}
\begin{align}
p_t^{\mathrm{base}}
&=\mathcal N\!\left(
\alpha_t p_t+(1-\alpha_t)m_t
\right),
\label{eq:dream_routing}\\
q_t
&=\operatorname{softmax}\!\left(
\log_{\epsilon}p_t^{\mathrm{base}}
+\frac{g_t r_t}{\tau}
\right).
\label{eq:dream_correction}
\end{align}
\end{subequations}
Here $\log_{\epsilon}x=\log\max(x,\epsilon)$ is elementwise, and $\tau>0$ scales the residual.
When only current or historical evidence is valid, $\alpha_t$ is fixed to $1$ or $0$, respectively.
The routing gate balances current and historical evidence, while the gated residual adapts the preference to geometry and history.
Validity, gate, residual, and state-update details appear in Appendix.

\subsection{Fusion and Policy Optimization}
\label{sec:optimization}
\label{sec:routefuse_policy}

\paragraph{Preference-conditioned fusion.}
A trainable RGB encoder extracts appearance features, which are aligned with depth-derived geometry through calibrated projection and interpolation on a $K\times R$ egocentric polar grid, with
$R=5$ radial bins.
The grid shares the angular convention of $q_t$ and uses current RGB-D observations.
Sector tokens derived from $q_t$ condition radial fusion, followed by neighboring-sector context exchange and bounded preference-based modulation.
Polar aggregation yields $z_t^{\mathrm{fuse}}=[q_t;z_t^{\mathrm{tail}}]\in\mathbb R^{512}$, where $z_t^{\mathrm{tail}}$ summarizes fused scene context and self-state $u_t$.
The explicit concatenation retains direct policy access to $q_t$.

\paragraph{Recurrent policy and optimization.}
Separate policy and value GRUs both receive the previous action $a_{t-1}$.
The policy GRU receives $z_t^{\mathrm{fuse}}$, whereas the value GRU receives $\operatorname{sg}(z_t^{\mathrm{fuse}})$.
Their actor and critic heads predict the action distribution $\pi_t$ and state value $V_t$, respectively.
Stop-gradient $\operatorname{sg}$ prevents value-regression gradients from updating DREAM or the fusion network.
We minimize an actor-side objective combining clipped PPO \citep{schulman2017proximal}, an action-entropy bonus, and a penalty on update-induced changes in navigation preference:
\begin{equation}
\begin{aligned}
\mathcal L_{\mathrm{policy}}
={}&\mathcal L_{\mathrm{PPO}}
-\lambda_H(S)\mathbb E_t[\mathcal H(\pi_t)]\\
&+0.01\,\mathbb E_t\!\left[
D_{\mathrm{KL}}\!\left(
\operatorname{sg}(q_t^{\mathrm{old}})
\Vert q_t^{\mathrm{new}}
\right)\right],
\end{aligned}
\label{eq:policy_objective}
\end{equation}
where $\mathcal L_{\mathrm{PPO}}$ is the negative clipped surrogate objective, and $\lambda_H(S)$ follows the stage-specific schedules in Appendix.
The KL term anchors update-time $q_t^{\mathrm{new}}$ to its fixed rollout-time reference $q_t^{\mathrm{old}}$.
During recurrent updates, $q_t^{\mathrm{new}}$ is recomputed causally from detached sequence-entry states.
The value branch uses clipped regression with return targets constructed from generalized advantage estimation (GAE).
Rewards combine geodesic progress, a per-step cost, a successful-stop bonus, and penalties for timeouts and repeated turning.
Fusion and training details are provided in Appendix.

\subsection{Custom Simulation Environment}
\label{sec:acoustic_simulation}

We construct a multi-source, reverberant simulation environment for training and evaluation in Matterport3D~\citep{chang2017matterport3d} using Habitat-Sim~\citep{savva2019habitat} and SoundSpaces 2.0~\citep{chen2022soundspaces2}.
Each episode contains one target and two to seven background emitters, drawn from 14 target-sound classes and 10 background-sound classes, respectively.
Emitters remain stationary within each episode, while source--receiver room impulse responses (RIRs) are rendered online as the agent moves or turns.
Rendering incorporates direct and indirect propagation, diffraction, and transmission.
Target audio cycles through ordered, pre-segmented clips, while background clips are configured and looped separately, with repeated classes or recordings permitted.
Each dry-audio window is normalized before source-wise convolution and mixing, producing 1-s observations at 16~kHz with four-channel FOA or binaural receivers.
Further details are provided in Appendix.
\section{Experiments}
\label{sec:experiments}
\subsection{Comparison with Baselines}
\label{sec:baseline_comparison}

\paragraph{Evaluation protocol and metrics.}
Methods share evaluation episodes and success criteria within each protocol.
For multi-source navigation, we report performance on Fixed500, a development evaluation suite of 500 episodes from 10 scenes excluded from navigation-policy training.
For the updated main navigation configurations, TargetDOA training also excludes all Fixed500 scenes.
We report success rate (SR), path- and action-weighted success (SPL and SNA), and final distance to goal (DTG).
We additionally report SoftSPL in the distance sensitivity analysis to account for partial progress toward the target.
SR is reported in percent, DTG in meters, and the remaining metrics lie in $[0,1]$.
All methods have a budget of 500 primitive actions and succeed only by issuing \textsc{Stop} in a designated range from the target. All failures and timeouts are included in the reported metrics.


\paragraph{Single-source transfer.}
We evaluate frozen policies on 994 fixed episodes from the SAVi MP3D semantic-navigation test split, excluding six episodes with target categories unsupported by ENMuS$^3$.
Each episode uses default SoundSpaces~2.0 propagation and a single source looping its full waveform, omitting the original emission duration and start offset.
All methods are evaluated without additional training or fine-tuning and use binaural inputs.
D2AVN uses the binaural TargetDOA frontend with DREAM and the frozen navigation policy.
Baselines include Random, ObjectGoal~\citep{batra2020objectnav,wijmans2019dd}, AV-Nav~\citep{chen2020soundspaces}, AV-WaN~\citep{chen2021waypoints}, and ENMuS$^3$~\citep{shi2025enmus3}.
ENMuS$^3$ uses its released checkpoint; AV-WaN retains its waypoint controller, with all primitive actions counted toward the budget and SNA.
\vspace{-5pt}
\begin{table}[ht]
    \centering
    \caption{
        \textbf{Frozen-policy transfer on SAVi-derived
        single-source episodes.}
    }
    \label{tab:single_source_transfer}
    \small
    \setlength{\tabcolsep}{3pt}
    \begin{tabular*}{\linewidth}{
        @{\extracolsep{\fill}}lllccc@{}
    }
        \toprule
        Method
        & SR$\uparrow$
        & SPL$\uparrow$
        & SNA$\uparrow$
        & DTG$\downarrow$ \\
        \midrule

        Random
        & 0.10 & 0.0010 & 0.0004 & 18.03 \\

        ObjectGoal
        & 2.62 & 0.0082 & 0.0028 & 17.39 \\

        AV-Nav
        & 3.32 & 0.0065 & 0.0025 & 11.12 \\

        AV-WaN
        & 6.14 & 0.0154 & 0.0112 & 15.24 \\

        ENMuS$^3$
        & 19.22 & 0.05121 & 0.03069 & \textbf{5.74} \\

        D2AVN(Ours)
        & \textbf{32.80}
        & \textbf{0.1928}
        & \textbf{0.1224}
        & 7.28 \\

        \bottomrule
    \end{tabular*}
\end{table}

As shown in Table~\ref{tab:single_source_transfer}, D2AVN achieves the highest SR, SPL, and SNA among the evaluated methods.
Compared with ENMuS$^3$, D2AVN improves SR from 19.22\% to 32.80\%, together with substantial improvements in path and action efficiency, while ENMuS$^3$ achieves the lowest DTG.

\paragraph{Dense multi-source navigation.}
We compare ENMuS$^3$~\citep{shi2025enmus3} and MAGNet~\citep{zeng2026savnce} with both D2AVN variants in the same custom simulation environment, using common navigation training splits, source configurations, playback rules, target information, action spaces, and rewards.
The main external comparison uses binaural input.
MAGNet is initialized from the official SAVN-CE distractor checkpoint
and adapted using category-based goals and 1-s audio windows.
The methods use their respective training and adaptation schedules.







\vspace{-5pt}
\begin{table}[ht]
    \centering
    \small
    \caption{ \textbf{Custom multi-source navigation results.} Best results among binaural methods are in bold.}
    \label{tab:custom_navigation}
    \begin{tabular*}{\linewidth}{@{\extracolsep{\fill}}llrrrr@{}}
        \toprule
        Method & Audio
        & SR$\uparrow$
        & SPL$\uparrow$
        & SNA$\uparrow$
        & DTG$\downarrow$ \\
        \midrule
        ENMuS$^3$ & Binaural
        & 12.4 & 0.0655 & 0.0361 & 11.99 \\

        MAGNet & Binaural
        & 14.8 & 0.1132 & 0.0596 & 12.612 \\

        \textbf{D2AVN} & Binaural
        & \textbf{26.4} & \textbf{0.1748}
        & \textbf{0.1182} & \textbf{11.380} \\
        \midrule
        D2AVN & FOA
        & 42.6 & 0.22905 & 0.15950 & 9.464 \\
        \bottomrule
    \end{tabular*}
\end{table}

\begin{figure}[ht]
    \centering
    \includegraphics[width=0.95\linewidth]{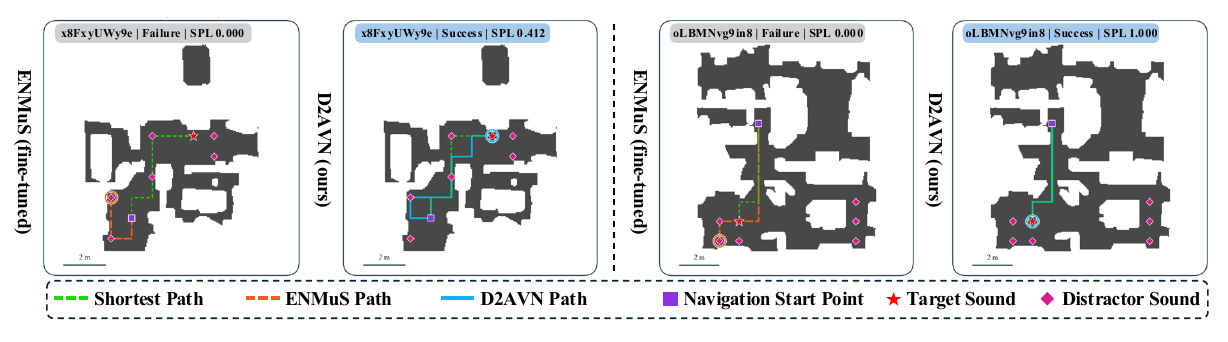}
    \caption{\textbf{Qualitative navigation comparison.}
    Each pair shows fine-tuned ENMuS$^3$ (left) and D2AVN (right) in the same scene.
    Orange dashed and blue solid lines denote their respective trajectories; green dashed lines indicate shortest paths.
}
    \label{fig:comparison}
\end{figure}

Tab.~\ref{tab:custom_navigation} reports complete evaluations on the same fixed set of 500 episodes from 10 scenes held out from navigation-policy training.
With binaural input, D2AVN achieves 26.4\% SR, improving over adapted ENMuS$^3$ and MAGNet by 14.0 and 11.6 percentage points, respectively.
It also achieves higher SPL and SNA and lower DTG than both baselines.
The FOA configuration achieves 42.6\% SR and the best performance across the four reported metrics.
Its results are reported separately because both the audio input and training history differ from those of the binaural configuration.
Figure~\ref{fig:comparison} presents selected qualitative examples from the earlier binaural checkpoint, showing successful target-reaching amid multiple distractors in cases where ENMuS$^3$ fails.

\subsection{Component Analysis}
\label{sec:ablation_studies}
\paragraph{TargetDOA: semantic, spatial, and supervision controls.}
We analyze TargetDOA with three controlled variants.
\emph{Without target prompt} replaces the query with a shared learned token;
\emph{Without spatial cues} zeros the directional FOA channels
while retaining the spatial encoder; and
\emph{Geometric supervision} replaces the target-only acoustic reference with the source bearing.
All variants use the same learned 24-bin direction head and matched training settings.
We evaluate three seeds on the same 240 mixtures from 15 scenes, querying both targets on each waveform.
\begin{table}[ht]
    \centering
    \caption{
        \textbf{Ablation studies on TargetDOA.}
        A and G denote acoustic and geometric supervision,
        respectively. MAE is reported in degrees and A30
        in percent.
    }
    \label{tab:ablation_targetdoa}
    \small
    \renewcommand{\arraystretch}{1.12}
    \begin{tabular*}{\linewidth}
        {@{\extracolsep{\fill}}llcccc@{}}
        \toprule
        Variant & Ref.
        & $\mathrm{MAE}_{\mathrm{aco}}\downarrow$
        & A30$\uparrow$
        & $\mathrm{MAE}_{\mathrm{geo}}\downarrow$
        & CE$\downarrow$ \\
        \midrule

        Full TargetDOA
        & A
        & \textbf{37.74}
        & \textbf{64.72}
        & 50.81
        & 2.961 \\

        Without target prompt
        & A
        & 60.69
        & 28.75
        & 66.47
        & \textbf{2.885} \\

        Without spatial cues
        & A
        & 91.99
        & 15.28
        & 89.10
        & 3.203 \\

        Geometric supervision
        & G
        & 50.13
        & 51.53
        & \textbf{39.27}
        & 3.625 \\

        \bottomrule
    \end{tabular*}
\end{table}

As shown in Table~\ref{tab:ablation_targetdoa}, removing either the target prompt or spatial cues substantially degrades acoustic-direction estimation, highlighting the importance of semantic target selection and spatial acoustic evidence.
Geometric supervision improves geometric-bearing accuracy but yields higher acoustic-direction errors, supporting the distinction between acoustic arrival estimation and geometric source localization.
Although removing the target prompt slightly reduces CE, the substantially degraded angular accuracy suggests that CE alone does not fully capture target-selective directional estimation performance. 
Results are macro-averaged across scenes, mixtures, and three training seeds. A30 denotes acoustic-reference Accuracy@30$^\circ$, and CE is computed against acoustic soft labels with $\kappa=8$.
\paragraph{DREAM: from acoustic evidence to navigation preference.}
We investigate the contribution of DREAM through inference-time interventions and independent retraining.
For inference-time interventions, we disable residual correction (\textit{w/o residual}) by setting $g_t=0$ while retaining history and evidence routing, or remove historical evidence (\textit{w/o history}) while preserving current-observation processing.
We also bypass DREAM entirely by setting $q_t=p_t$ at inference. All three interventions share the same trained checkpoint and evaluation episodes.
We additionally train a navigation policy from scratch without DREAM (\textit{DREAM off, from scratch}), directly forwarding the acoustic distribution $q_t=p_t$ throughout training and inference while retaining the downstream policy GRU.
\begin{table}[!ht]
    \centering
    \caption{
    \textbf{DREAM ablations.}
        Residual-off, No-history, and DREAM-off (inference)
        are inference-time interventions.
        The last row reports independent retraining without DREAM.
        }
    \label{tab:dream_interventions}
    \small
    \setlength{\tabcolsep}{6pt}
    \renewcommand{\arraystretch}{1.1}
    \begin{tabular*}{\linewidth}{
        @{\extracolsep{\fill}}lcccc@{}
    }
        \toprule
        Variant
        & SR (\%)$\uparrow$
        & SPL$\uparrow$
        & SNA$\uparrow$
        & DTG (m)$\downarrow$ \\
        \midrule
        Full DREAM
        & \textbf{42.6}
        & 0.2290
        & 0.1595
        & \textbf{9.46} \\

        Residual-off
        & 35.2
        & 0.1671
        & 0.1162
        & 9.89 \\

        No-history
        & 38.2
        & \textbf{0.2304}
        & \textbf{0.1654}
        & 9.90 \\

        DREAM-off (inference)
        & 30.2
        & 0.1064
        & 0.0717
        & 10.24 \\
        \midrule
        DREAM-off (from scratch)
        & 31.2
        & 0.1874
        & 0.1216
        & 11.06 \\

        \bottomrule
    \end{tabular*}
\end{table}

\begin{figure}[ht]
    \centering
    \includegraphics[width=0.8\linewidth]{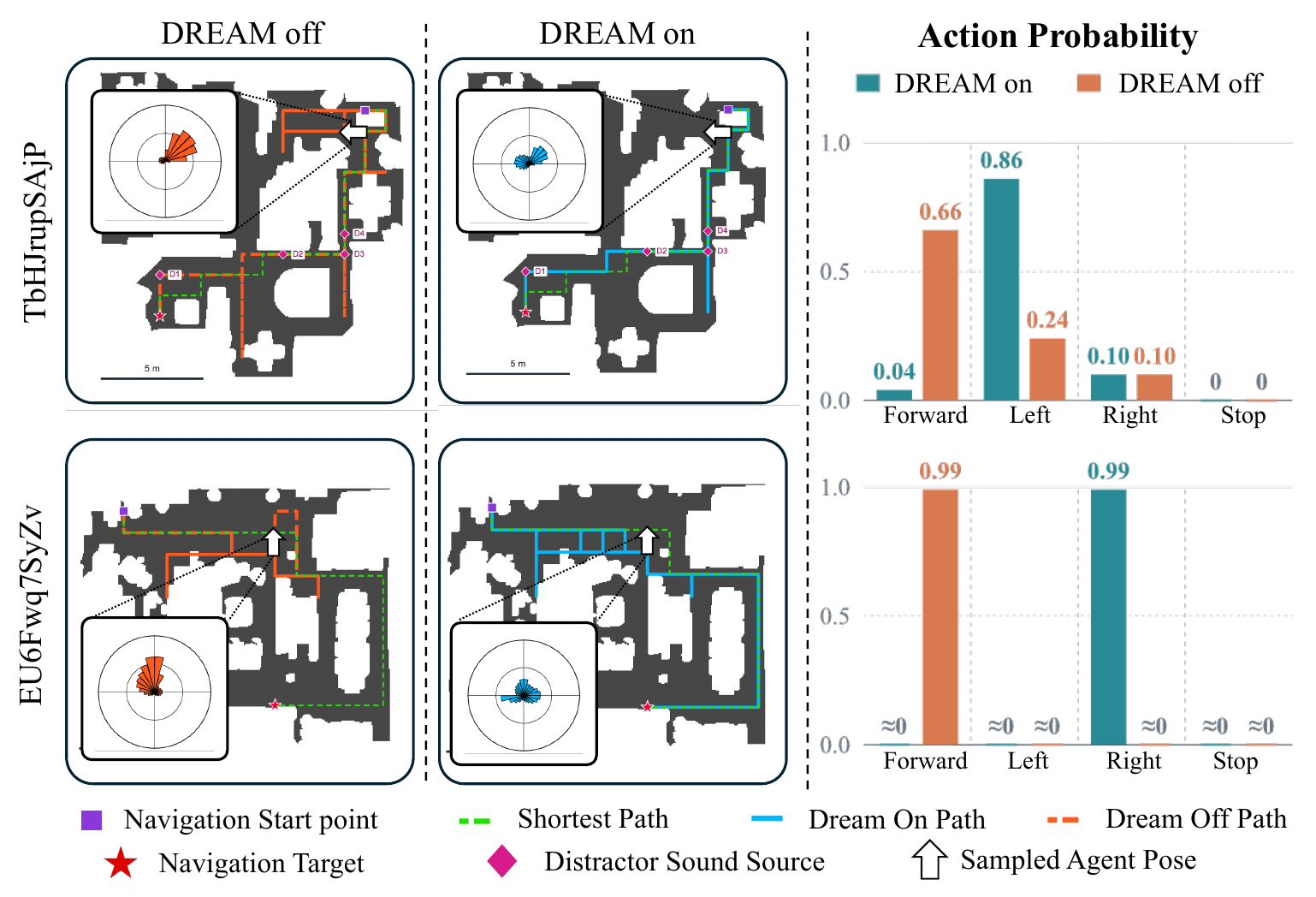}
    \caption{
        \textbf{DREAM adapts directional guidance for geometry-aware navigation.}
        Orange and blue denote \emph{DREAM off} and \emph{DREAM on} trajectories, respectively.
    }
    \label{fig:dream_qualitative}
\end{figure}

\begin{figure}[ht]
    \centering
    \includegraphics[width=0.95\linewidth]{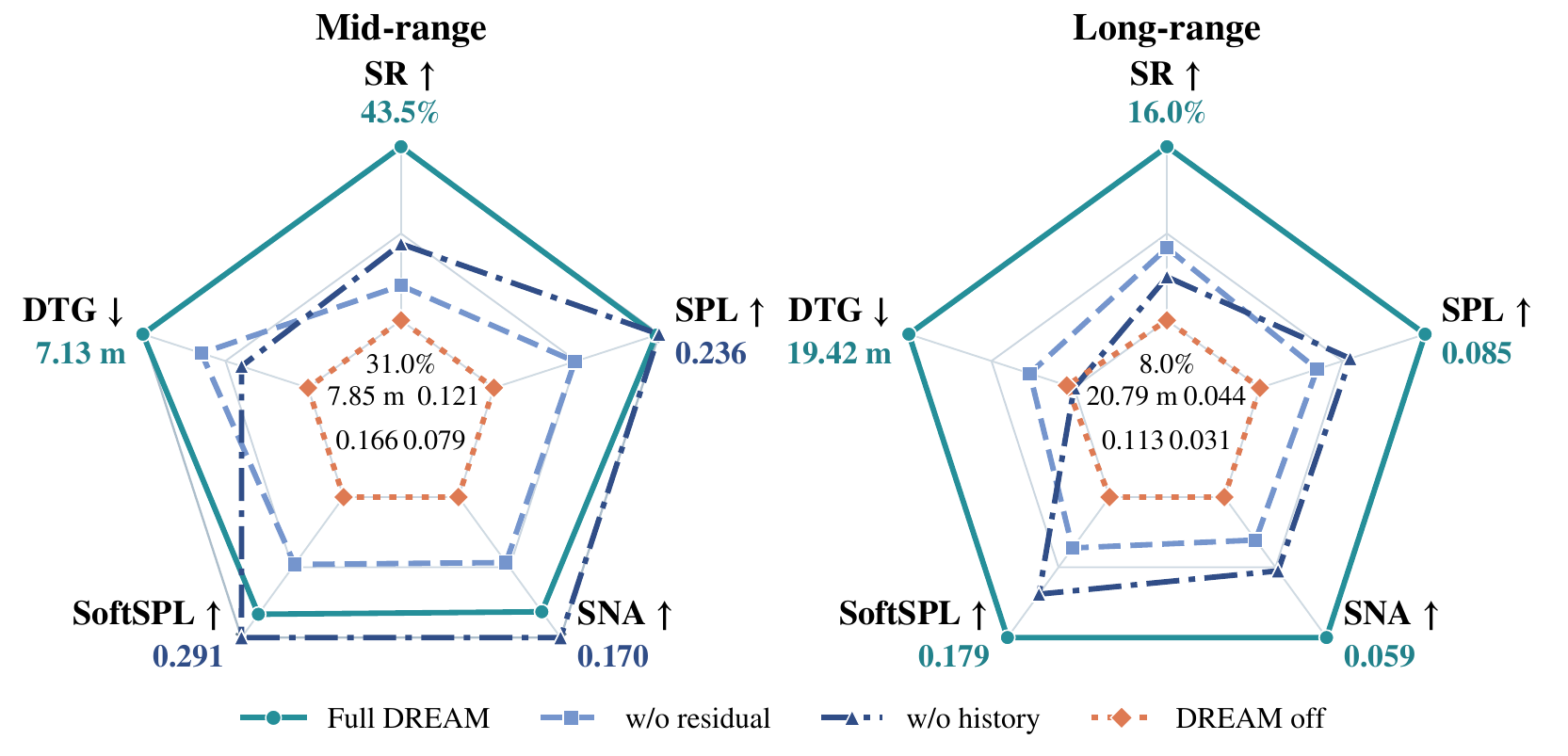}
    \caption{
        \textbf{DREAM interventions on mid- and long-range navigation.}
        Mid-range and Long-range denote initial shortest navigable path lengths of $[10,20)$~m and $[20,50)$~m, respectively.
    }
    \label{fig:dream_sensitivity}
    \vspace{-5pt}
\end{figure}

As shown in Table~\ref{tab:dream_interventions}, Full DREAM achieves the highest SR (42.6\%) and lowest DTG (9.46\,m), highlighting the importance of directional adaptation for effective navigation.
Removing residual correction reduces SR by 7.4 percentage points and substantially degrades SPL and SNA.
Removing history lowers SR by 4.4 points but slightly improves SPL and SNA, suggesting that temporal context supports more successful episodes with a small efficiency trade-off.
The independently retrained DREAM-off policy achieves 31.2\% SR, with higher SPL and SNA than its inference-only counterpart. 
Figure~\ref{fig:dream_qualitative} illustrates this adaptation at the action level: by incorporating local geometry and history, DREAM shifts the policy’s action probabilities at the marked poses, favoring decisions that support more effective navigation in the shown examples.
We further examine the contribution of DREAM across different initial shortest-path distances through inference-time interventions.
We additionally report SoftSPL, which accounts for partial progress toward the target while considering path efficiency.
As shown in Fig.~\ref{fig:dream_sensitivity}, Full DREAM improves SR over DREAM off by 12.5 and 8.0 percentage points in mid- and long-range navigation, respectively.
Removing residual correction consistently degrades all five metrics across both distance groups, highlighting the importance of geometry-conditioned directional adaptation.
The contribution of historical evidence varies with navigation distance. At mid-range, Full DREAM achieves the highest SR and lowest DTG, while removing history yields slightly higher SPL, SNA, and SoftSPL. This suggests a potential trade-off between immediate responsiveness and temporal consistency.
At long range, Full DREAM achieves the best performance across all five metrics, suggesting that integrating historical directional evidence becomes particularly beneficial over extended trajectories.

\section{Conclusion, Limitations and Future Work}

\paragraph{Conclusion.}
We presented D2AVN, a direction-decoupled framework for efficient audio-visual navigation in multi-source and reverberant environments.
TargetDOA extracts target-specific acoustic arrival evidence from complex mixtures, while DREAM transforms this evidence into reward-aligned navigation preferences using local geometry and egomotion-aligned history.
These preferences explicitly guide visual--geometric fusion and recurrent action prediction.
Experiments demonstrate that D2AVN outperforms existing binaural baselines in navigation success, path efficiency, and action efficiency.
Further analyses highlight the importance of directional adaptation and temporal context, particularly in long-range navigation.
Together, these findings establish direction decoupling as an effective approach to exploiting acoustic cues for efficient navigation in complex soundscapes.

\paragraph{Limitations and Future Work.}
Our simulation-based evaluation does not fully capture real microphone responses or room acoustics.
Moreover, the multi-source protocol incorporates target-level safeguards to preserve audibility.
Reliable navigation under near-complete target masking is not ensured, and the minimum required target audibility remains unquantified.
Accordingly, future work will investigate real-world transfer, moving sources, and broader acoustic conditions, including navigation robustness across controlled levels of target audibility.

\subsection*{AI use statement}
In this work, we used generative AI tools to obtain feedback on
research methodology and experiments and to assist with interpreting
results. Additionally, we used these tools for manuscript drafting and language polishing, literature retrieval and discovery, and creating schematic illustrations and graphical elements for figures.
We have reviewed all AI-assisted work.
Specifically, we checked methodological descriptions and interpretations
against our implementation and experimental records, verified cited
references against their original sources, and inspected generated
illustrations for consistency with their intended schematic meaning.
The generated illustrations serve explanatory purposes rather than
constituting experimental evidence.
We take responsibility for the final content of this work, including
text, claims, references, and artifacts produced with the aid of
generative AI.

\subsection*{Ethics statement}
This work studies audio-visual navigation in simulated indoor environments
using existing scene, audio, and pretrained-model resources.
The reported navigation experiments involve simulated agents.
Our simulation-based evaluation does not establish deployment safety,
which would require additional validation.

\subsection*{Reproducibility statement}
Section~3 describes the model architecture, acoustic supervision, and
navigation optimization, while Section~4 specifies the evaluation
protocols, baseline configurations, metrics, and component studies.
Additional implementation and training details for TargetDOA and DREAM
are provided in the appendices.
The custom environment's rendering, playback, and mixing settings are detailed in Appendix.

\bibliography{iclr2027_conference}
\bibliographystyle{iclr2027_conference}
\clearpage

\end{document}